\PassOptionsToPackage{disable}{endfloat}
\expandafter\def\csname ver@endrotfloat.sty\endcsname{9999/01/01}
\documentclass[useAMS,usenatbib,referee]{biom}

\newtheorem{proposition}{Proposition}
\gdef\ALGO{Proposition}

\usepackage{amsmath,amsfonts,graphicx,booktabs}
\usepackage[hidelinks,hypertexnames=false]{hyperref}
\graphicspath{{figures/}}
\providecommand{\arbic}{\arabic}

\newcommand{\paperTitle}{A multiscale test for spatial organization in multiplexed tissue images}
\hypersetup{pdftitle={\paperTitle},pdfauthor={Sanghun Jung and Hoseung Song}}
\makeatletter
\let\ps@titlepage\ps@empty
\def\ps@draftheads{\let\@mkboth\@gobbletwo
  \def\@oddhead{\small\itshape Multiscale testing for spatial organization \hfill\normalfont\small\thepage}
  \def\@evenhead{\small\thepage\hfill\itshape S. Jung and H. Song}
  \def\@oddfoot{}\def\@evenfoot{}}
\makeatother
\title[Multiscale testing for spatial organization]{\paperTitle}
\author{Sanghun Jung\emailx{rex2571@kaist.ac.kr}\\
Department of Mathematical Sciences, KAIST, Daejeon, South Korea
\and
Hoseung Song\emailx{hoseung@kaist.ac.kr}\\
Department of Industrial and Systems Engineering, KAIST, Daejeon, South Korea}

\begin{document}
\pagestyle{draftheads}
\raggedbottom
\begin{abstract}
Ripley's $K$-function is widely used to characterize the spatial organization of cells in multiplexed tissue images. In practice, however, the relevant spatial scale is often unknown, and a test of $K$ statistic at a single radius may miss patterns that vary across scales. Combining two-sided $p$-values across radii discards the signs of the deviations from the null expectation. We propose Multi-KAMP, a multiscale test of random labeling that accounts for both the magnitudes and the relative signs of these deviations. The proposed test incorporates the covariance structure across radii to capture spatial patterns that may be difficult to detect at individual scales. Conditional on the observed cell locations and the number of target cells, we express the exact covariance matrix as a weighted sum of two matrices, characterize its invertibility, and establish a chi-square limit for the test statistic under suitable conditions. Simulation studies demonstrate the effectiveness of Multi-KAMP in detecting complex spatial patterns and illustrate how its relative performance depends on the underlying spatial structure. We use Multi-KAMP scores from tumor images of patients with high-grade serous ovarian cancer to examine the association between immune-cell organization and overall survival.
\end{abstract}


\maketitle


\section{Introduction}\label{sec:intro}

Advances in spatial proteomics allow researchers to measure protein expression in individual cells and map their locations within tissue samples \citep{hickey2022spatial}. These data make it possible to study how the spatial organization of different cell populations relates to disease progression and patient outcomes. In cancer research, for example, tumors with similar proportions of immune cells may exhibit markedly different spatial patterns, with immune cells dispersed throughout the tissue in some tumors and concentrated in specific regions in others \citep{lee2020multiplex}. Such differences in spatial organization may provide clinically relevant information beyond that captured by cell abundance alone \citep{soupir2026}. In ovarian cancer, both proximity between immune cell types and clustering within a cell type have been associated with overall survival \citep{steinhart2021, wilson2022tumor}.

A common measure of spatial clustering is Ripley’s $K$-function \citep{baddeley2015}. For a stationary point process with intensity $\lambda$, $\lambda K(r)$ represents the expected number of other points within distance $r$ of a typical point. Under complete spatial randomness (CSR) in the plane, $K(r)=\pi r^2$. Since Ripley’s $K$ is a function of the radius $r$, statistical inference at a single radius requires investigators to specify the spatial scale of interest in advance.

It is often easier to specify a plausible range of radii than to select one for testing. For rectangular images, a common rule of thumb sets the maximum radius at one quarter of the shorter side length \citep{Samorodnitsky2024SPOT,go2026adaptive}. However, this geometric bound provides little guidance on which radius to select within that range, particularly when the distances over which cells interact are unknown \citep{wrobel2026}.

The interpretation of $K(r)$ also depends on the reference distribution. Immune cells can appear clustered relative to a homogeneous Poisson process simply because cells of all types concentrate in the same regions. Random labeling accounts for this variation by conditioning on all cell locations and the number of immune cells. \cite{diggle1991} used random labeling to compare the $K$-functions of cases and controls. In the context of spatial proteomics, \cite{wilson2022tumor} quantified immune-cell clustering by subtracting the mean $K$ statistic over random permutations of the cell labels from the observed statistic. To avoid the computational burden of repeated permutations, \cite{wrobel2026} developed $K$ adjustment by analytical moments of the permutation distribution (KAMP), which provides closed-form expressions for the mean and variance of the $K$ statistic under random labeling. KAMP enables efficient detection of immune-cell clustering at a given radius even in the presence of spatial inhomogeneity.

\begin{figure}[h!]
	\centering
	\includegraphics[width=\linewidth]{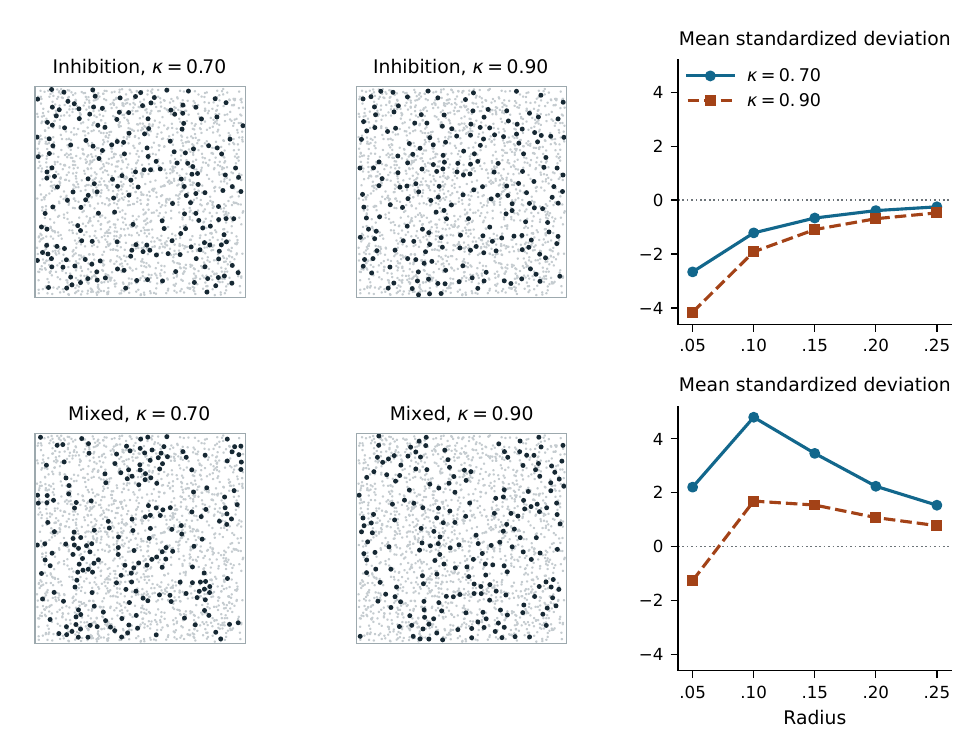}
	\caption{Simulated immune-cell patterns under spatial inhibition alone (top) and a combination of short-range inhibition and broader clustering (bottom). The four maps show 200 immune cells (dark points) among the same 2000 cell locations. Each curve shows the mean standardized deviation from the random-labeling expectation, averaged over 1000 labelings for each of five separate configurations of 2000 cells with 200 targets. For the mixed pattern with $\kappa=0.90$, the mean deviation changes sign between the two smallest radii.}
	\label{fig:profiles}
\end{figure}

Even with this adjustment, the choice of radius remains important. For example, immune cells may exhibit short-range inhibition and clustering at larger spatial scales. Because $K(r)$ is cumulative, a deficit of immune-cell pairs at short distances can partially or completely offset an excess of pairs at intermediate distances, making such patterns difficult to detect at a single radius. Figure \ref{fig:profiles} illustrates how the mean standardized deviation from the random labeling expectation can change sign between nearby radii.

Several methods have been developed to assess spatial patterns across multiple scales. Global envelope tests compare an observed summary curve with curves simulated under a specified null model \citep{global2017}. \cite{lang2013} developed a quadratic test based on Ripley’s \(K\)-function evaluated at multiple radii under a homogeneous Poisson model.

Another strategy is to conduct a separate test of random labeling at each radius. Without adjustment, rejecting the global null if any individual test is significant can inflate the familywise error rate. One can instead combine the resulting $p$-values into a single global test using, for example, the Cauchy combination test (CCT) of \cite{liu2020cauchy}). When these $p$-values are two-sided, however, the signs of the deviations are lost. Information about the relative signs can be particularly valuable when deviations at nearby radii are strongly positively correlated under random labeling.

In this paper, we propose Multi-KAMP, a test of random labeling that jointly evaluates deviations of the observed $K$ statistic from its conditional expectation across a prespecified set of radii. We express the exact covariance matrix under random labeling as a weighted sum of two matrices computed from the cell locations. We use this representation to construct a quadratic statistic that accounts for the magnitudes and relative signs of the deviations, characterize when the covariance matrix is invertible, and establish a chi-square limit under suitable conditions for a fixed number of radii. We evaluate Multi-KAMP in simulations under a range of spatial patterns. We then use the Multi-KAMP statistic as a patient-level covariate in a Cox proportional hazards model for overall survival in patients with high-grade serous ovarian cancer (HGSOC).

The remainder of the paper is organized as follows. We introduce Multi-KAMP in Section~\ref{sec:test} and establish its asymptotic null distribution in Section~\ref{sec:calibration}. Simulation studies in Section~\ref{sec:simulation} assess the type I error rate and power of the proposed test. Section~\ref{sec:application} turns to survival analysis, with a simulation study and an application to the HGSOC cohort. We conclude with a discussion in Section~\ref{sec:discussion}.


\section{The Multi-KAMP test}\label{sec:test}


\subsection{Random labeling and Ripley's $K$-function}

Let $x_1,\ldots,x_n$ denote the locations of $n\geq 4$ cells in a planar observation window $A$ of area $|A|$. Let $X_i=1$ if cell $i$ belongs to the target population and $X_i=0$ otherwise. Let $m=\sum_{i=1}^n X_i$ denote the number of target cells, where $2\leq m\leq n$. Conditional on the observed cell locations and $m$, we consider the following hypotheses:
\[
\begin{aligned}
	H_0 &: \text{All } \binom{n}{m} \text{ possible sets of target cells are equally likely.}\\
	H_A &: \text{These sets are not all equally likely.}
\end{aligned}
\]
Under $H_0$, the cell labels are exchangeable across the observed locations even when the overall cell density varies across the tissue. We are particularly interested in departures from random labeling that manifest as spatial \emph{clustering} or \emph{inhibition} at one or more spatial scales. Throughout Sections \ref{sec:test} and \ref{sec:calibration}, we take all moments under $H_0$ conditional on the observed cell locations and $m$.

Before examining the target labels, we select $p$ radii $0<r_1<\cdots<r_p$. For $i\ne j$, let $\ell_{ij}=\|x_i-x_j\|$ denote the Euclidean distance between cells $i$ and $j$. At each radius $r_s$, we assign the pair $(i,j)$ the weight
\[
W_{ij}^{(s)}=e_{ij}\mathbf{1}\{\ell_{ij}\leq r_s\},\qquad s=1,\ldots,p,
\]
where $e_{ij} = e_{ji} > 0$ is an edge correction weight that depends only on the cell locations and the observation window and is common to all radii. We set $W^{(s)}_{ii}=0$. We use translation correction, which divides $|A|$ by the area of overlap between $A$ and its translate by $x_i-x_j$, subject to a fixed upper bound on the weight. The results also hold for unit weights.

The product $X_iX_j$ selects pairs in which both cells belong to the target population. Let $\widehat{K}(r)$ denote the estimated $K$-function for the target population at radius $r$. At each selected radius $r_s$, this estimate equals the window area times the mean weight over all $m(m-1)$ ordered pairs of distinct target cells,
\begin{equation} \label{eq:counts}
	K_s:=\widehat{K}(r_s)=\frac{|A|}{m(m-1)}\sum_{i\ne j} W^{(s)}_{ij}X_iX_j .
\end{equation}
Under random labeling, the probability that both cells in a given pair receive the target label is $m(m-1)/\{n(n-1)\}$. Hence
\begin{equation} \label{eq:mean}
	\mu_s=\mathbb{E}(K_s)=\frac{|A|}{n(n-1)}\sum_{i\ne j} W^{(s)}_{ij} .
\end{equation}
Thus, the expected $K$ statistic for the target population equals the $K$ statistic computed from all cells \citep{wrobel2026}. Let $D_s=K_s-\mu_s$. An excess of  weighted target pairs within distance $r_s$ $(D_s > 0)$ suggests spatial clustering, whereas a deficit $(D_s < 0)$ suggests inhibition relative to random labeling.


\subsection{Exact covariance and the test statistic} \label{subsec:cov}

When the relevant spatial scale is unknown, a test based on Ripley's $K$ at a single radius may fail to detect certain spatial patterns. We therefore propose a multiscale test that jointly evaluates the signed deviations $D_1,\ldots,D_p$ across the selected radii. 

A pair counted at one radius contributes at every larger radius, and distinct pairs can share a cell. Fixing the total number of target cells can also induce dependence between disjoint pairs. To account for this dependence, we derive the covariance matrix $\Sigma$ of $\boldsymbol{D}=(D_1,\ldots,D_p)^\top$. Since the null expectations are fixed under random labeling, we have 
\[
\Sigma_{st}=\operatorname{Cov}(D_s,D_t) =\operatorname{Cov}(K_s,K_t), \qquad s,t\in\{1,\ldots,p\}.
\]

The covariance matrix $\Sigma$ can be expressed as a weighted sum of two matrices. The first compares the weights assigned to the same pair at two radii. Writing $\bar W_s=\mu_s/|A|$ for the mean weight over all ordered pairs of distinct cells, we define
\[
(M_2)_{st}=\sum_{i\ne j}\left(W^{(s)}_{ij}-\bar W_s\right)\left(W^{(t)}_{ij}-\bar W_t\right).
\]
The second compares the total weight of pairs involving the same cell at two radii. This total is the weighted degree of the cell. Subtracting the mean degree across cells gives the centered degree of cell $i$,
\[
g_{si}=\sum_{j\ne i}W^{(s)}_{ij}-(n-1)\bar W_s .
\]
The second matrix has entries
\[
(M_3)_{st}=\sum_{i=1}^n g_{si}g_{ti}.
\]
The following proposition gives a closed-form expression for the covariance matrix across radii under random labeling. The representation in terms of $M_2$ and $M_3$ will also be useful for establishing finite-sample invertibility and the asymptotic null distribution of the proposed statistic.
\begin{proposition}
	Under $H_0$, the covariance matrix of $\boldsymbol D$ is given by
	\begin{equation} \label{eq:cov}
		\Sigma=\frac{2|A|^2(n-m)}{m(m-1)n(n-1)(n-2)(n-3)}\left\{(n-m-1)M_2+2(m-2)M_3\right\}.
	\end{equation}
\end{proposition}
The diagonal entries recover the single-radius KAMP variances \citep{wrobel2026}. The off-diagonal entries quantify the dependence across radii. An equivalent expression for the covariance between two radii was obtained by \cite{chetwynd1998estimating} under sampling without replacement from a fixed set of locations. We derive (\ref{eq:cov}) directly by grouping products of centered pair weights according to the number of distinct cells involved. The proof is provided in Supplement A.1.

When $\Sigma$ is invertible, we define the Multi-KAMP statistic as the squared Mahalanobis distance of the observed deviations from zero,
\begin{equation} \label{eq:Q}
	Q=\boldsymbol{D}^\top\Sigma^{-1}\boldsymbol{D}.
\end{equation}
Large values of $Q$ provide evidence against random labeling and may reflect spatial clustering, inhibition, or a combination of the two across spatial scales. 

To illustrate how Multi-KAMP accounts for the relative signs of the deviations, let $Z_s=D_s/\sqrt{\Sigma_{ss}}$ denote the standardized deviation at radius $r_s$. For a single radius, $Q=Z_1^2$. For two radii, let $\rho$ denote the correlation between $Z_1$ and $Z_2$ under $H_0$. Then
\begin{equation} \label{eq:contrast}
	Q=\frac{(Z_1+Z_2)^2}{2(1+\rho)} +\frac{(Z_1-Z_2)^2}{2(1-\rho)}.
\end{equation}
Since $\operatorname{Var}(Z_1-Z_2)=2(1-\rho)$ under $H_0$, the two standardized deviations are expected to be similar when $\rho$ is close to one. Consequently, deviations of opposite signs can provide strong evidence against random labeling even when their individual magnitudes are relatively small. For example, consider two configurations, $(Z_1,Z_2)=(1,1)$ and $(1,-1)$. Both yield identical two-sided $p$-values at each radius under a standard normal approximation. However, when $\rho=0.9$, the corresponding values of $Q$ are approximately 1.05 and 20, respectively. Thus, $Q$ accounts for the relative signs of the deviations, whereas combining their two-sided $p$-values discards this information. Reversing all signs simultaneously leaves $Q$ unchanged.


\subsection{Finite-sample invertibility} \label{subsec:invert}

To examine when $\Sigma$ is invertible, we group pairs of cells into distance bands. The first band contains pairs with $\ell_{ij}\leq r_1$, and band $s$ contains pairs with $r_{s-1}<\ell_{ij}\leq r_s$ for $s=2,\ldots,p$. Because the edge correction weights are common to all radii, only pairs in band $s$ contribute to $K_s-K_{s-1}$ for $s\ge 2$. The corresponding increments $D_1, D_2-D_1,\ldots,D_p-D_{p-1}$ represent the excess or deficit of weighted target pairs in each distance band relative to random labeling, on the $K$ scale.

We can recover the original deviations by taking cumulative sums of these increments. Because this transformation is linear and invertible, replacing the deviations and their covariance matrix in (\ref{eq:Q}) by the increments and their covariance matrix leaves $Q$ unchanged whenever $\Sigma$ is invertible.

A band is \emph{occupied} if it contains at least one pair of distinct cells, regardless of their labels. An empty band gives a zero increment for every labeling, making $\Sigma$ singular. Even when every band is occupied, a nontrivial linear combination of the increments can be constant.

\begin{theorem} \label{th:rank}
	For $2\leq m\leq n-2$, $\Sigma$ is positive definite if and only if every band is occupied and at least one of the following conditions holds.
	\begin{itemize}
		\item[(i)] The distance between at least one pair of cells exceeds $r_p$.
		\item[(ii)] Two pairs in the same band have different edge correction weights.
	\end{itemize}
	For $m=n-1$, $\Sigma$ is positive definite if and only if $M_3$ is positive definite. For $m=n$, $\Sigma=0$.
\end{theorem}

For example, suppose $e_{ij}=1$ for every pair and all pairwise distances are at most $r_p$. Then $K_p=|A|$ for every labeling, so the last radius contributes no information. More generally, for $2\leq m\leq n-2$, (\ref{eq:cov}) implies that singularity occurs precisely when some nonzero choice of coefficients $u_1,\ldots,u_p$ makes $\sum_{s=1}^p u_s W^{(s)}_{ij}$ constant over all $i\ne j$. Supplement A.2 proves the criterion by examining this combination one band at a time.


\section{Null distribution and calibration} \label{sec:calibration}


When $\Sigma$ is invertible, the null expectation of $Q$ is exactly $p$, since $\mathbb{E}(Q)=\operatorname{tr}(\Sigma^{-1}\Sigma)$. We now establish its asymptotic null distribution as $n\to\infty$ for a fixed number of radii $p$. The cell locations, target counts, and weights may vary with $n$.

Recall from Section \ref{subsec:cov} that $g_{si}$ is the centered weighted degree of cell $i$ at radius $r_s$. To see how each cell contributes to the variation in $D_s$, we use the exact decomposition
\begin{equation} \label{eq:projection}
	D_s=\frac{2|A|}{m(n-2)}\sum_{i=1}^n g_{si}(X_i-m/n)+\varepsilon_s , \qquad s=1,\ldots,p,
\end{equation}
where the first term is the linear projection of $D_s$ onto the centered labels and the remainder $\varepsilon_s$ is uncorrelated with each label. Since $\sum_i g_{si}=0$, the sum in (\ref{eq:projection}) equals the sum of the centered degrees of the $m$ target cells. Under $H_0$, these cells form a simple random sample without replacement.

To establish the joint normal limit of $\Sigma^{-1/2}\boldsymbol{D}$, we use the Cram\'er--Wold device. For any fixed $v\ne 0$, we have $v^\top\Sigma^{-1/2}\boldsymbol{D}=u^\top\boldsymbol{D}$, where $u=\Sigma^{-1/2}v$ may vary with $n$. Applying the coefficients $u_1,\ldots,u_p$ to the centered pair weights and the centered degrees gives the respective sums of squares
\[
u^\top M_2u =\sum_{i\ne j}\left\{\sum_{s=1}^p u_s \left(W_{ij}^{(s)}-\bar W_s\right)\right\}^2, \qquad u^\top M_3u=\sum_{i=1}^n\left(\sum_{s=1}^p u_sg_{si}\right)^2.
\]

\begin{theorem} \label{th:clt}
	Suppose that $p$ is fixed and that $m/n$ is bounded away from zero and one as $n\to\infty$. Assume that $M_3$ is positive definite for all sufficiently large $n$ and that
	\[
	\sup_{u\ne 0}\frac{u^\top M_2u}{u^\top M_3u}\longrightarrow 0, \qquad \sup_{u\ne 0}\frac{\max_{1\le i\le n}\left(\sum_{s=1}^p u_s g_{si}\right)^2}{u^\top M_3u}\longrightarrow 0.
	\]
	Then $\Sigma$ is positive definite for all sufficiently large $n$ and, under random labeling,
	\[
	\Sigma^{-1/2}\boldsymbol{D}\xrightarrow{d}N_p(0,I_p), \qquad Q\xrightarrow{d}\chi^2_p ,
	\]
	where $\Sigma^{-1/2}$ is the symmetric inverse square root.
\end{theorem}

The first limit in the assumptions of Theorem~\ref{th:clt} ensures that the remainder in (\ref{eq:projection}) has negligible variance relative to the linear term for every linear combination. The second ensures that no single cell dominates the sum of squared centered degrees for any linear combination. A finite-population central limit theorem \citep{liding2017} then applies to the linear term. The  proof can be found in Supplement A.3.

\begin{corollary} \label{th:sufficient}
	Suppose that $p$ is fixed, $m/n$ is bounded away from zero and one, and the weights $W^{(s)}_{ij}$ are uniformly bounded. If $\lambda_{\min}(M_3)/n^2\to\infty$, then the conclusions of Theorem~\ref{th:clt} hold.
\end{corollary}

For unit vectors $u$, bounded weights give a uniform $O(n^2)$ bound on both numerators in Theorem~\ref{th:clt}, while $u^\top M_3u\geq\lambda_{\min}(M_3)$. Thus, the eigenvalue condition implies both limits (Supplement A.4).

\begin{figure}[h!]
	\centering
	\includegraphics[width=\linewidth]{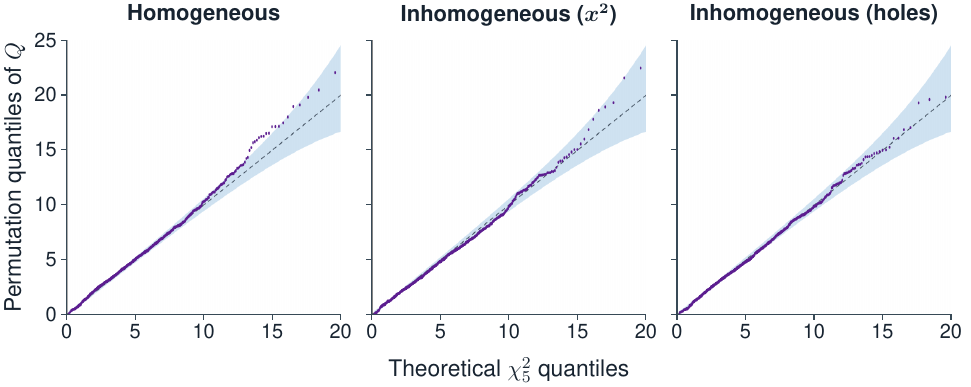}
	\caption{Q--Q plots for 1000 random labelings per image ($\lambda_n=2000$, $\pi_0=0.10$). Shading shows pointwise 95\% reference bands around the line of equality.}
	\label{fig:qq}
\end{figure}

Figure~\ref{fig:qq} illustrates the approximation in Theorem~\ref{th:clt} for one image per background (Section~\ref{subsec:design}). With five radii, the permutation quantiles of $Q$ closely follow the $\chi^2_5$ quantiles over most of the distribution. 

Based on Theorem \ref{th:clt}, the $p$-value of the proposed test can be approximated by $\Pr(\chi_p^2\geq Q_{\mathrm{obs}})$, where $Q_{\mathrm{obs}}$ denotes the observed value of the test statistic. This approximation allows us to perform statistical inference without repeated permutations of cell labels.

When there are few target cells, the chi-square approximation can yield $p$-values that are too small (Section \ref{subsec:results}). In this setting, we recommend calibrating $Q$ by permutation. For each of $B$ independent draws, we select $m$ of the $n$ cells uniformly without replacement and assign them the target label. Let $Q_b$ denote the statistic for draw $b$. The Monte Carlo permutation $p$-value is
\begin{equation} \label{eq:perm}
	p_{\mathrm{perm}}=
	\frac{1+\sum_{b=1}^{B}\mathbf{1}\{Q_b\geq Q_{\mathrm{obs}}\}}{B+1}.
\end{equation}
Under $H_0$, the observed and simulated statistics are exchangeable, so counting ties as exceedances gives a valid conditional test. Since the cell locations and the number of target cells remain fixed, the conditional expectations and covariance matrix need to be computed only once. Supplement A.5 provides computational details.


\section{Simulation studies} \label{sec:simulation}


\subsection{Simulation design and competing tests} \label{subsec:design}

We first assess how well Multi-KAMP controls type I error under random labeling as cell density and the proportion of target cells vary. We then compare its power with that of single-radius KAMP and tests that combine $p$-values across radii. The alternatives include clustering at different spatial scales, inhibition of varying strength, and mixed patterns in which short-range inhibition coexists with clustering at larger scales.

We simulate cell locations in the unit square under three spatial backgrounds. For the homogeneous background, we use a Poisson process with constant intensity $\lambda_n$. For the first inhomogeneous background, the intensity at $(x,y)$ is $3\lambda_n x^2$. For the second, we create holes by removing cells from the homogeneous process with higher probability near five randomly chosen centers. In all three cases, $\lambda_n$ denotes the expected cell count before any removal, and the observation window remains the full square. We use the \texttt{R} packages \texttt{spatstat} and \texttt{scSpatialSIM}
\citep{baddeley2015,soupir2025}.

For random labeling and clustering, we consider five intensities, $\lambda_n=1000,2000,\ldots,5000$, for each background. To assess type I error, we use three nominal target proportions, $\pi_0=0.01,0.05,0.10$, giving 45 settings in all. For comparison, the median immune-cell proportion in the ovarian cancer data in Section~5 is 4.5\% (interquartile range, 1.6\%--9.9\%) \citep{wrobel2026}. Under the null hypothesis, we independently assign each cell the target label with probability $\pi_0$. Conditional on the target count, this yields random labeling.

To generate clustering, we select candidate targets using a probability surface formed by $k$ spatial kernels of width $\sigma$. If the proportion of candidates exceeds $\pi_0$, we remove excess target labels at random. Otherwise, we retain all candidates. Figure~\ref{fig:cluster} shows the 60 settings obtained by crossing the three backgrounds and five intensities with $\pi_0=0.01,0.05$ and $(\sigma,k)=(0.03,50),(0.105,25)$. We also examine both kernel configurations at $\pi_0=0.10$ and a third configuration, $(\sigma,k)=(0.18,25)$, at all three target proportions.

For spatial inhibition and mixed patterns, we select $m=\max\{2,\operatorname{round}(\pi_0 n)\}$ targets sequentially. We accept a cell only if its distance from every previously selected target exceeds $\kappa/(2\sqrt{m})$. For inhibition alone, we visit cells in a uniformly random order. For mixed patterns, the visiting order favors cells near 20 random centers. At $\kappa=0$, the two schemes yield random labeling and clustering alone, respectively. For each background, we vary $\kappa$ from 0 to 1 in steps of 0.05 at $(\lambda_n,\pi_0)=(2000,0.10)$ and $(5000,0.05)$. Supplement B.1 describes how we generate the spatial patterns.

Multi-KAMP uses five radii ($0.05,0.10,0.15,0.20,0.25$). The largest is one quarter of the side length of the window (Section \ref{sec:intro}). To illustrate the effect of choosing a single radius, we report separate KAMP tests at $r=0.05,0.15,0.25$. The original KAMP test assesses excess clustering \citep{wrobel2026}. To allow for inhibition as well, we use two-sided $p$-values $P_s=2\Phi(-|Z_s|)$, where $\Phi$ is the standard normal distribution function. We combine the $p$-values from all five radii using either the Bonferroni correction, $\min\{1,5\min_s P_s\}$, or the CCT with equal weights \citep{liu2020cauchy}.

We generate 3000 images per setting to estimate type I error and 1000 per setting to estimate power, drawing new cell locations for each image. All tests use the same images, translation edge correction, and conditional moments under random labeling. Unless otherwise specified, we test at the 5\% level and calibrate $Q$ using the $\chi^2_5$ distribution.

To assess how the choice of test statistic affects power, we compare $Q$ with the maximum absolute standardized deviation $M=\max_s|Z_s|$. Since $\min_s P_s=2\Phi(-M)$, the maximum test uses only the smallest two-sided $p$-value. We hold the cell locations and target count fixed and use the same permutations to calibrate both statistics. Supplement B.2 gives further details.


\subsection{Simulation results} \label{subsec:results}

\begin{figure}[h!]
	\centering
	\includegraphics[width=\linewidth]{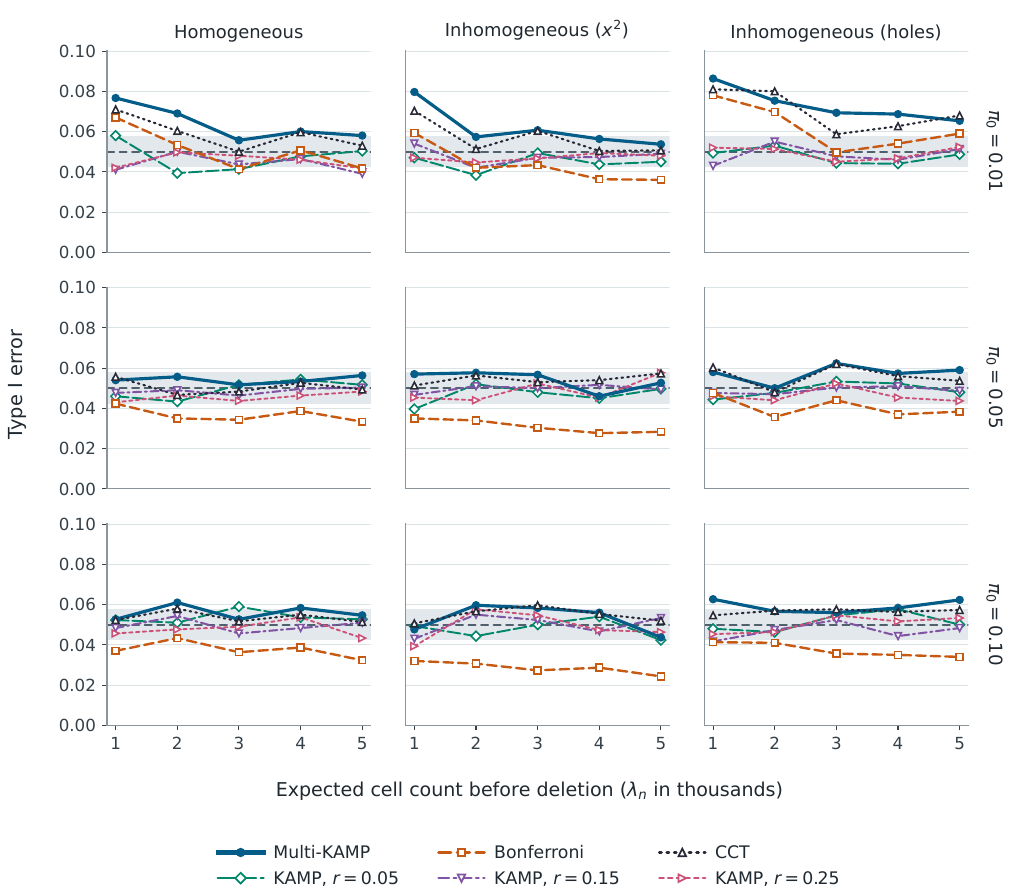}
	\caption{Empirical type I error rates under random labeling for target proportions of 1\%, 5\%, and 10\% (top to bottom). Each point is based on 3000 independent images. The dashed line marks the nominal 5\% level. Shading shows the pointwise 95\% reference range (4.23\% to 5.80\%) when the true type I error rate is 5\%.}
	\label{fig:null}
\end{figure}

\noindent\textit{Type I error.} Across the three spatial backgrounds, Multi-KAMP maintains type I error rates close to the nominal 5\% level at target proportions of 5\% and 10\% (Figure \ref{fig:null}). The empirical type I error rates average 5.52\% and 5.60\%, respectively, over the 15 combinations of background and cell intensity. CCT and single-radius KAMP yield similar results, whereas Bonferroni is conservative.

At a target proportion of 1\%, we observe some inflation, particularly at low cell intensities. Averaged over the three backgrounds, the type I error rate for Multi-KAMP decreases from 8.09\% at $\lambda_n=1000$ to 5.90\% at $\lambda_n=5000$. The highest rate (8.63\%) occurs on the background with holes at $\lambda_n=1000$, where the median target count is six. We therefore recommend permutation calibration for images with few target cells (Section~\ref{sec:calibration}).

\begin{figure}[h!]
	\centering
	\includegraphics[width=\linewidth]{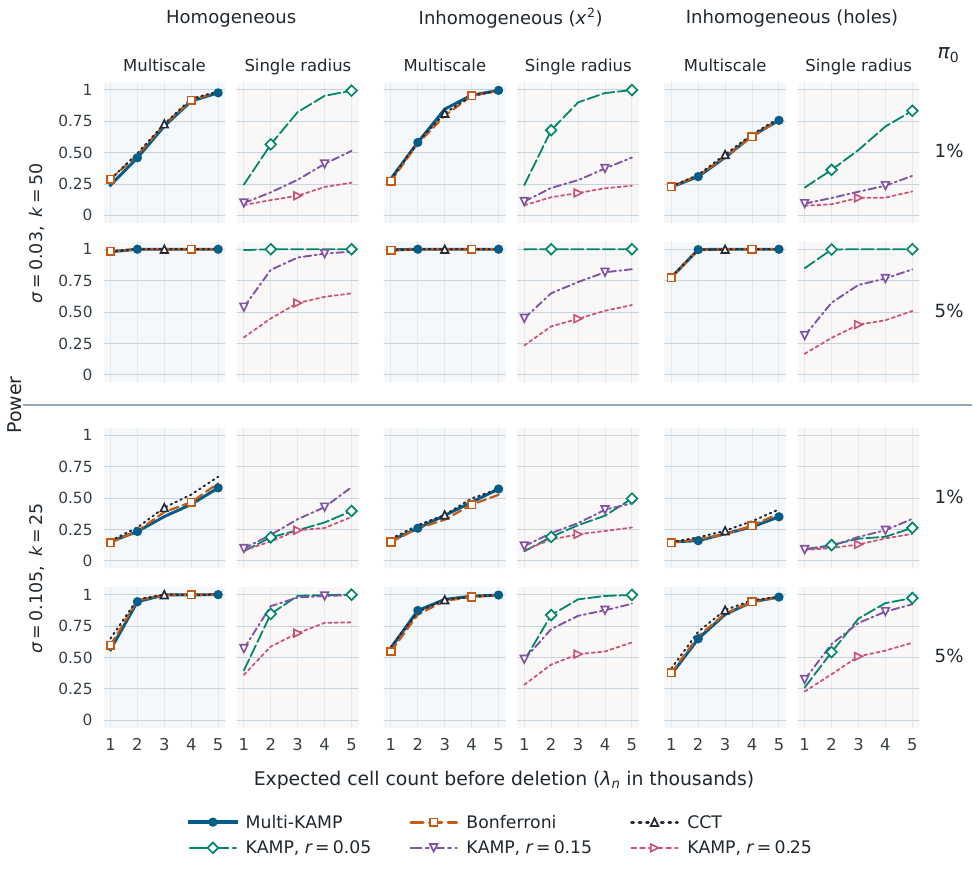}
	\caption{Power under clustering at the 5\% level for multiscale tests (left) and single-radius KAMP tests (right). For each $(\sigma,k)$, the upper and lower rows show nominal target proportions of 1\% and 5\%, respectively. Each estimate uses 1000 images.}
	\label{fig:cluster}
\end{figure}

\noindent\textit{Power under clustering.} Figure \ref{fig:cluster} shows that power generally increases with both cell intensity and target cell abundance across all three spatial backgrounds. For single-radius KAMP, the most informative radius varies with the spatial extent of clustering. Among the three radii, $r=0.05$ yields the highest power in all 30 settings with $(\sigma,k)=(0.03,50)$. For $(\sigma,k)=(0.105,25)$, however, $r=0.15$ yields the highest power in 17 of the 30 settings.

Across the 60 settings in Figure~\ref{fig:cluster}, Multi-KAMP achieves 69.2\% average power using the same five radii throughout. Averaging the highest estimated single-radius power in each setting gives 69.1\% for the three radii shown and 70.6\% for all five radii. These benchmarks allow the best radius to vary across settings. Multi-KAMP achieves similar power without having to identify that radius in advance.

Bonferroni and CCT also perform well under clustering alone, with average power of 69.3\% and 70.7\%, respectively, in Figure~\ref{fig:cluster}. Differences in type I error warrant caution when comparing power at a target proportion of 1\%. When we increase the target proportion to 10\%, all three multiscale tests achieve approximately 98\% power on average for the two kernel configurations in the figure. With the widest kernels, $(\sigma,k)=(0.18,25)$, CCT has somewhat higher average power (43.7\%) than Multi-KAMP (40.2\%) and Bonferroni (40.0\%) across the 45 settings.

\begin{figure}[h!]
	\centering
	\includegraphics[width=\linewidth]{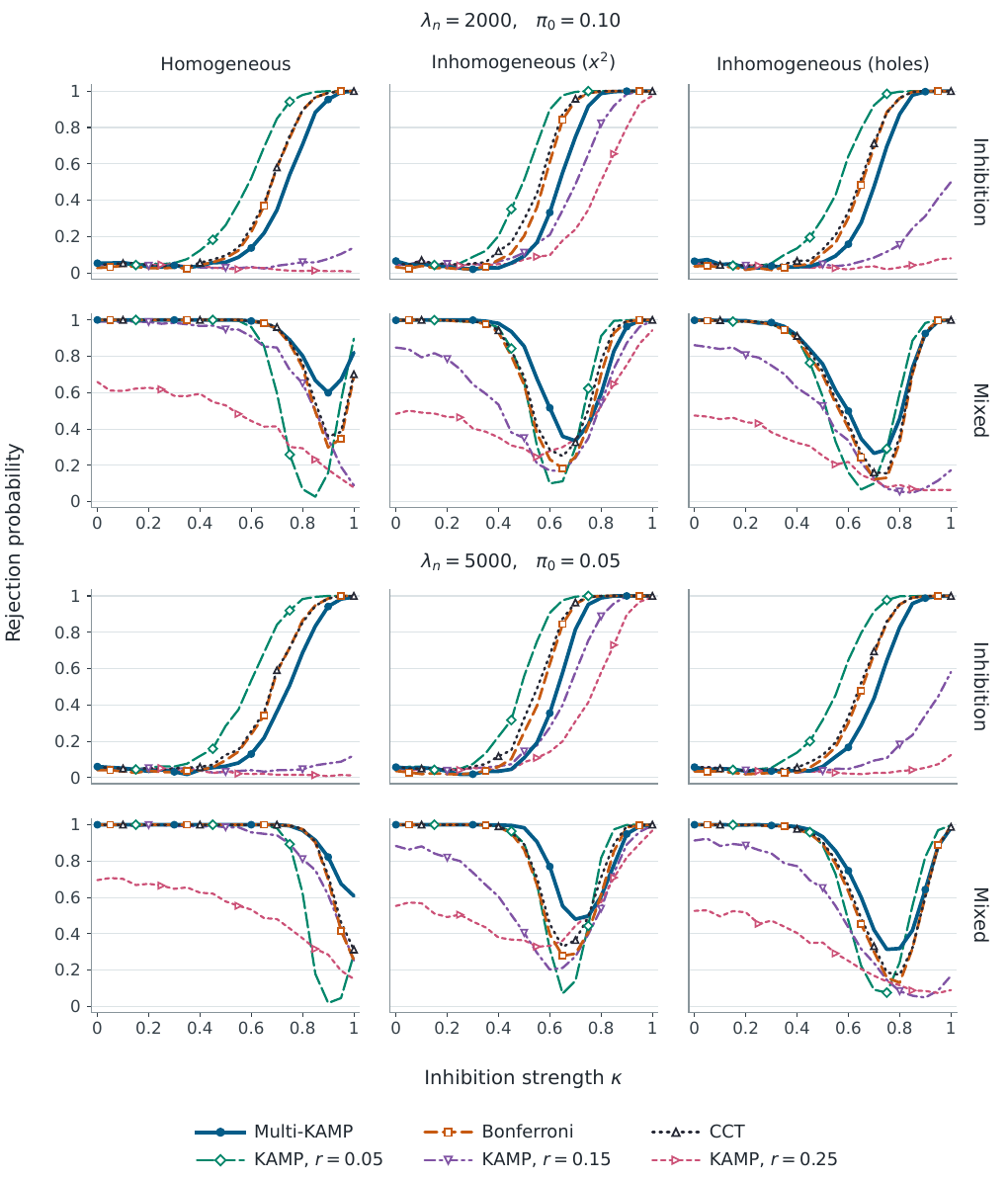}
	\caption{Rejection probabilities at the 5\% level as inhibition strength $\kappa$ increases. Each pair of rows shows inhibition alone and inhibition combined with clustering. At $\kappa= 0$, these reduce to random labeling and clustering alone, respectively. Each estimate uses 1000 images.}
	\label{fig:sweeps}
\end{figure}

\noindent\textit{Power under spatial inhibition and mixed patterns.} Under spatial inhibition alone, KAMP at $r=0.05$ has the highest power in all six settings at $\kappa=0.70$ (Figure~\ref{fig:sweeps}). On the homogeneous background with $(\lambda_n,\pi_0)=(2000,0.10)$, power is 84.8\% for this test, 58.0\% for both Bonferroni and CCT, and 34.5\% for Multi-KAMP. A single short radius can therefore be preferable when the range of inhibition is known.

The advantage of Multi-KAMP is most apparent when short-range inhibition and broader clustering occur together. For the same background, intensity, and target proportion, power at $r=0.05$ falls from 100\% at $\kappa=0$ to 2.7\% at $\kappa=0.85$ and then rises to 89.7\% at $\kappa=1$. As inhibition strengthens, the deficit of close pairs first offsets and then outweighs the excess due to clustering.

Multi-KAMP retains substantially more power near this transition. At $\kappa=0.90$, its power is 59.9\%, compared with 29.9\% for Bonferroni and 35.8\% for CCT. None of the three single-radius tests exceeds 34.7\% power. The most powerful test varies with $\kappa$, but a consistent pattern emerges when we compare the lowest power attained by each test over the 21 values of $\kappa$. In all six settings, Multi-KAMP has the highest minimum estimated power, exceeding the next highest minimum by 8.5 to 29.5 percentage points.

\noindent\textit{Power under permutation calibration.} With cell locations and target counts fixed, both permutation tests have empirical type I error rates near 5\%. Under inhibition alone at $\kappa=0.70$, power is 29.0 percentage points higher for $M$ than for $Q$. For the mixed pattern at $\kappa=0.90$, $Q$ outperforms $M$ by 25.0 percentage points. In this case, the mean standardized deviations at the two smallest radii have opposite signs (Figure~\ref{fig:profiles}). The two-radius decomposition in (\ref{eq:contrast}) illustrates how $Q$ can capture a contrast between nearby radii that $M$ does not reflect. Supplement B.2 reports the full comparison (Tables~S1 and~S2).


\section{Immune-cell organization and overall survival in ovarian cancer}\label{sec:application}


\subsection{Multi-KAMP for survival analysis}\label{subsec:cox-score}

We examine whether the spatial organization in a patient's tumor image is associated with overall survival. For patient $i$, we compute $Q_i$ from (\ref{eq:Q}) using the same radii for all patients and the conditional mean and covariance matrix for that patient's image. We fit the Cox proportional hazards model 
\[
h_i(t)=h_0(t)\exp\{\gamma^\top U_i+\beta g(Q_i)\},
\]
where $U_i$ contains the adjustment covariates and $g$ specifies the scale of the spatial score. We use a two-sided Wald test of $\beta=0$ to assess the association with survival across patients.

We consider two forms of the Multi-KAMP score as covariates in the Cox model. The first uses the test statistic directly, with $g(Q)=Q$. Since $Q$ is a squared Mahalanobis distance and can take very large values, we also consider $g(Q)=\log(1+Q)$, which compresses the upper tail of the score distribution while preserving the ordering of patients. We examine both forms in the simulation studies and the ovarian cancer analysis.

An alternative is to fit a separate Cox model at each radius and combine the two-sided Wald $p$-values using the equally weighted Cauchy combination test \citep{liu2020cauchy}. We call this procedure KAMP--CCT when the covariates are the same signed deviations $D_i(r)=K_i(r)-\mu_i(r)$ used to construct $Q_i$. Here $K_i(r)$ is the immune-cell Ripley's $K$ statistic and $\mu_i(r)$ is its expectation under random labeling in image $i$. We also consider the spatial omnibus test (SPOT) of \citet{Samorodnitsky2024SPOT} that uses Besag's $L$ with isotropic edge correction in the radius-specific models.


\subsection{Simulation studies} \label{subsec:cox-sim}

We examine how the scale of the Multi-KAMP score affects power to detect an association with survival. We compare Multi-KAMP, which combines spatial deviations within each image, with KAMP--CCT and SPOT, which combine Wald $p$-values across radii. We simulate 1000 cohorts of 100 patients, each contributing one image. In each cohort, 50 images follow random labeling and 50 exhibit clustering. Both groups use the intensity gradient in Section~\ref{subsec:design} with $\lambda_n=2000$ and $\pi_0=0.05$. For clustering, we set $\sigma=0.105$ and $k=25$.

We generate exponential event times with rate $\log(2)/12$ in the clustered group. The random-labeling group has the same rate under the null and 0.4 times that rate under the alternative, giving a hazard ratio of 2.5 for the clustered group. Independently, we draw a censoring time uniformly from $(0,12)$ with probability 0.20 and set it to infinity otherwise. All methods use the same simulated patients and outcomes. Each Cox model includes only the spatial covariate.

We use radii $r\in\{0.05, 0.10, 0.15, 0.20, 0.25\}$ for the multiscale analyses. As in Section~\ref{subsec:design}, we report single-radius results at 0.05, 0.15, and 0.25. For SPOT, we retain radii at which $L$ is positive in at least 20\% of images. All five radii meet this criterion in every simulated cohort.

Within the clustered group, the hazard is the same for all patients even though $Q$ varies widely. In this setting, estimated power is 72.7\% for $Q$ and 87.6\% for $\log(1+Q)$, with empirical type I error rates of 6.2\% and 5.3\%, respectively (Table~S3 in Supplement~B.3). On the log scale, the power of Multi-KAMP is comparable to that of KAMP--CCT (87.3\%) and the best of the three single-radius tests shown in Table~S3 (88.7\% at $r=0.05$). Multi-KAMP achieves this level of power with a single Cox model without requiring prior knowledge of the most informative radius.


\subsection{Application to ovarian cancer data} \label{subsec:ovarian-results}

In an exploratory analysis of patients with HGSOC, \cite{wrobel2026} found that evidence for an association between immune-cell clustering and overall survival varied with the radius. We revisit this cohort to examine whether the magnitude of the departure from random labeling across several radii is associated with survival after adjustment for immune-cell abundance.

Of the 128 patients in the University of Colorado study \citep{jordan2020,steinhart2021}, 103 contributed a pretreatment primary tumor sample. We analyze one image per patient, restricting the analysis to cells in regions annotated as tumor tissue. The convex hull of these cells defines the observation window. We classify cells positive for at least one of CD3, CD8, CD19, or CD68 as immune cells, counting each cell only once. The median (interquartile range) counts per image are 10,373 (7,350--13,156) for all cells and 409 (159--886) for immune cells \citep{wrobel2026}.

As in Section~\ref{subsec:cox-sim}, we evaluate Multi-KAMP on both scales and compare it with KAMP--CCT and SPOT. All three methods use the same five radii, $r\in\{20,40,80,120,200\}$, in image coordinate units. To examine how the association varies with the radius, we also fit separate Cox models using the signed KAMP deviation $D_i(r)$ and the conventional Ripley's $K$ difference $K_i(r)-\pi r^2$ at each of the 195 radii greater than 5 on a grid of 200 equally spaced values from 0 to 200.

We measure overall survival from diagnosis to death. All Cox models adjust for age at diagnosis, cancer stage (III--IV versus I--II), and the proportion of immune cells in the tumor region. Supplement~C (Table~S4) reports adjusted hazard ratios for an increase of one standard deviation in each Multi-KAMP score.

\begin{figure}[h!]
	\centering
	\includegraphics[width=\linewidth]{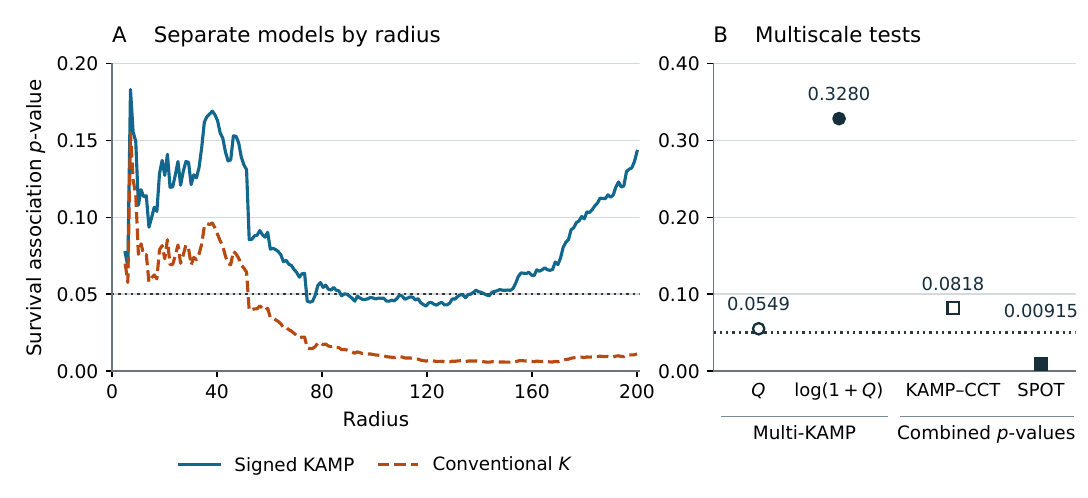}
	\caption{Association of immune-cell organization with overall survival in 103 patients with HGSOC. (A) Pointwise Wald $p$-values for the signed KAMP deviation and conventional $K$ at each radius, without adjustment for multiple testing. (B) Wald $p$-values for the two Multi-KAMP scores and the combined $p$-values for KAMP--CCT and SPOT. All models adjust for age, stage, and immune-cell proportion. The vertical scales differ. Dotted lines mark $p=0.05$.}
	\label{fig:survival}
	\par\vspace*{12pt}
\end{figure}

During follow-up, 67 patients died and 36 were right-censored. For both single-radius KAMP and conventional Ripley's $K$, the pointwise $p$-values fall below 0.05 at some radii and exceed it at others (Figure~\ref{fig:survival}A). Conventional Ripley's $K$ yields smaller pointwise $p$-values than single-radius KAMP at all 195 radii. These comparisons are exploratory.

Neither Multi-KAMP score shows a statistically significant association with overall survival at the 5\% level ($p=0.0549$ for $Q_i$ and $p=0.3280$ for $\log(1+Q_i)$). KAMP--CCT, which uses the same signed deviations as Multi-KAMP, yields a combined $p$-value of 0.0818, whereas SPOT yields a combined $p$-value of 0.00915 (Figure~\ref{fig:survival}B).

Despite combining information across radii in different ways, Multi-KAMP and KAMP--CCT lead to the same conclusion at the 5\% significance level. Both methods assess departures from random labeling conditional on the observed cell locations and the number of immune cells. In contrast, Besag's $L$ used in SPOT, like conventional Ripley's $K$, can also reflect variation in the underlying cell density within a tissue sample. The difference between KAMP--CCT and SPOT, which use the same radii and the same combination rule, highlights the importance of the choice of spatial measure when assessing associations with survival.


\section{Discussion}\label{sec:discussion}

Investigators studying immune-cell organization can often specify a range of biologically plausible distances even when they have little information about the scale at which a spatial pattern is most pronounced. Multi-KAMP allows them to test for departures from random labeling over this range. The exact conditional covariance matrix describes how much the deviations at different radii are expected to vary together under random labeling. When two deviations are strongly positively correlated, even a modest excess of pairs at one radius and a modest deficit at the other can provide substantial evidence against the null hypothesis.

Our simulations illustrate when this information is most useful. Under clustering alone, the most informative radius varies with the spatial extent of clustering. Across the settings in Figure~\ref{fig:cluster}, Multi-KAMP achieves average power comparable to that obtained by choosing the best of the three single-radius tests separately for each setting. A single short radius can be preferable when inhibition is the primary concern and its range is known. The advantage of Multi-KAMP is clearest when inhibition at short distances coexists with clustering at larger distances. As these effects offset one another in the cumulative $K$ statistic, evidence at an individual radius can weaken considerably. The contrast between nearby radii can remain informative even in this case.

Two practical considerations follow. First, the distance bands introduced in Section~\ref{sec:test} provide a way to assess the choice of radii before examining the target labels. For example, two consecutive radii convey identical information if no cell pairs fall in the intervening band. After a global rejection, the signed increments across bands can help describe the distances at which target pairs are more or less frequent than expected. Formal inference for individual bands would require accounting for multiple comparisons. Second, even a large image can contain very few target cells. In such cases, we recommend permutation calibration, which allows the same conditional covariance matrix to be used for every labeling.

The ovarian cancer analysis illustrates how Multi-KAMP can summarize spatial organization across multiple radii in a single patient-level covariate. In the HGSOC cohort, neither Multi-KAMP score shows a statistically significant association with overall survival after adjustment for clinical covariates and immune-cell abundance. An interesting direction for future research is to extend this framework by incorporating the signed increments across distance bands introduced in Section~\ref{subsec:invert} into survival models. Such an extension would allow investigators to examine how the association with survival varies with both the spatial scale and the direction of departure from random labeling.


\section*{Data availability}
The processed ovarian cancer imaging data are distributed through the Bioconductor package \texttt{VectraPolarisData} \citep{vectra2026}. The code for implementing Multi-KAMP and reproducing the simulation and data analysis results is available on GitHub at \url{https://github.com/hoseungs/multi-kamp}.

\section*{Supplementary materials}
Supplement~A provides proofs and computational details. Supplement~B describes the simulation procedures and reports additional results for the spatial and survival analyses (Tables~S1--S3). Supplement~C reports adjusted hazard ratios for the ovarian cancer cohort (Table~S4).

\section*{Acknowledgements}
This work was supported, in part, by the National Research Foundation of Korea(NRF) grants (RS-2022-NR068758,RS-2026-25471551,RS-2026-25517529) funded by the Korea government(MSIT).


\bibliographystyle{biom}
\bibliography{reference}

\end{document}